\documentclass[conference]{IEEEtran}
\IEEEoverridecommandlockouts

\usepackage{amsmath,amssymb,amsfonts}
\usepackage{booktabs}
\usepackage{multirow}
\usepackage{microtype}
\usepackage{float}
\usepackage{dblfloatfix}
\usepackage{graphicx}
\usepackage{cite}
\usepackage{xcolor}
\usepackage{balance}
\usepackage{url}

\begin{document}

\title{Off with Their Heads: \\A Head-Level Study of Speech SSL Spoof Detectors\thanks{The title alludes to Shakespeare's recurring line ``Off with his head'' (e.g.\ \emph{Richard~III}); it refers here to the ablation of attention heads.}}

\author{\IEEEauthorblockN{Mohamed Mallat$^{1}$, Michele Panariello$^{1}$, Massimiliano Todisco$^{1}$, Nicholas Evans$^{1}$, Anthony Larcher$^{2}$}
\IEEEauthorblockA{$^{1}$EURECOM, Sophia Antipolis, France \qquad $^{2}$LIUM, Le Mans Universit\'e, France\\
mohamed.mallat@eurecom.fr, michele.panariello@eurecom.fr, massimiliano.todisco@eurecom.fr,\\
evans@eurecom.fr,
anthony.larcher@univ-lemans.fr}}

\maketitle

\begin{abstract}

Self-supervised speech backbones are standard frontends for deepfake speech detection, yet their decision mechanisms remain poorly understood. Layer-wise probing can identify model layers where the most salient information emerges, but not how attention heads within that layer divide the work. Using query-key/output-value circuit decomposition and the ablation of head pathways, we  analyse what each writes, where it attends and how it contributes to detection.  For the most informative layers of the backbones we analyse, detection depends on only a subset of heads and, crucially, on what they write, not where they attend. Heads act not as general deepfake detectors but as specialised detectors for particular attacks or artefacts. This functional structure appears across layers in both base-sized backbones studied here but head roles are attack- and corpus-specific, and cannot be predicted using attention statistics. We demonstrate considerable improvements in out-of-domain detection performance by ablating heads that degrade generalisation, without retraining, hence `off with their heads' .
\end{abstract}


\section{Introduction}
\label{sec:intro}

Self-supervised speech models such as WavLM~\cite{chen2022wavlm} and Wav2Vec2~\cite{baevski2020wav2vec2} are standard frontends for deepfake speech detection. Layer-wise probing of these backbones consistently identifies intermediate transformer layers as the most discriminative~\cite{pasad2021layerwise,wang2024wavlm,naacl2025layerwise}. But knowing which layer carries the most salient information does not explain how that layer contributes to detection. Each transformer layer aggregates twelve attention heads operating in parallel. It is not known whether all twelve contribute equally, whether some actively interfere, or whether the role of a given head is fixed by the backbone or merely by the attacks it encounters under testing.

Head-level analyses have so far focused on adjacent objectives. Structured pruning approaches~\cite{wang2023taskagnostic} learn head masks via $L_0$ regularization to reduce inference cost. Post-hoc explanation methods for deepfake detection, such as LIME-based attribution~\cite{iwax2025}, expose input regions that correlate with predictions. What remains open is which attention heads contribute causally to detection, and whether their function transfers to attacks that are unseen during training.

We apply causal head-level analyses to two frozen self-supervised backbones for deepfake speech detection. Following the circuit decomposition framework of~\cite{elhage2021framework}, for each attention head at the best probe layer we ablate each of two paths: the value and output projection (OV path: \emph{what} the head writes to the residual stream) and the query and key projections (QK path: \emph{where} the head attends), and measure the resulting change in the detection equal error rate (EER). We compare per-head causal effects on seen and held-out attacks in the ASVspoof~5 benchmark~\cite{wang2024asvspoof5}, for WavLM-base and Wav2Vec2-base backbones.
We make four contributions, each established for the two base-sized backbones we analyse.
First, by adapting the query-key/output-value (QK/OV) circuit decomposition~\cite{elhage2021framework} to a frozen SSL backbone, we show causally that decisions depend on \emph{what} a few heads write, not \emph{where} they attend, while a smaller subset acts to hurt detection. 
We also show that the head role
is a property of the backbone, not the classifier, and attention statistics do not reveal the heads that matter most~\cite{jain2019attention,wiegreffe2019attention}. 
Second, we show that, when inspected attack-by-attack, heads are \emph{specialists} rather than general detectors.  
A head that looks like a solid detector based upon averaged detection results can owe almost all of its effect to a single attack.
Third, we show that the causal role of each head is not fixed: the same head can help detection on one set of attacks and hurt it on another, so which heads matter for detection depends on the test data and not on the backbone itself.
Roles shift with the attack and across corpora, with per-head rankings barely correlating. 
Last,
we show how head roles and rankings can be exploited as a pruning rule.
The ablation of heads that fail to generalise improves detection performance substantially, 
 with no retraining.
 Detection EERs for in-domain settings fall by up to 65\% relative and by up to 73\% for out-of-domain settings. 
We show that the same approach transfers to a substantially larger system, XLSR+AASIST~\cite{tak2022sslantispoofing}, where 32 of 384 heads are pruned rather than 64 of 144, and to a different training corpus.
 The role decomposition method can therefore be exploited with other systems but the head-role assignment is local.
Code and head-level results are publicly available.\footnote{\url{https://github.com/<your-username>/off-with-their-heads}}

Section~\ref{sec:relwork} positions our contribution against prior work. Section~\ref{sec:method} details the OV/QK ablation methodology. Section~\ref{sec:setup} describes the experimental setup. Section~\ref{sec:results} presents results across both backbones. Section~\ref{sec:discussion} discusses implications and limitations.
\begin{figure*}[t!]
  \centering
  \includegraphics[width=0.55\textwidth]{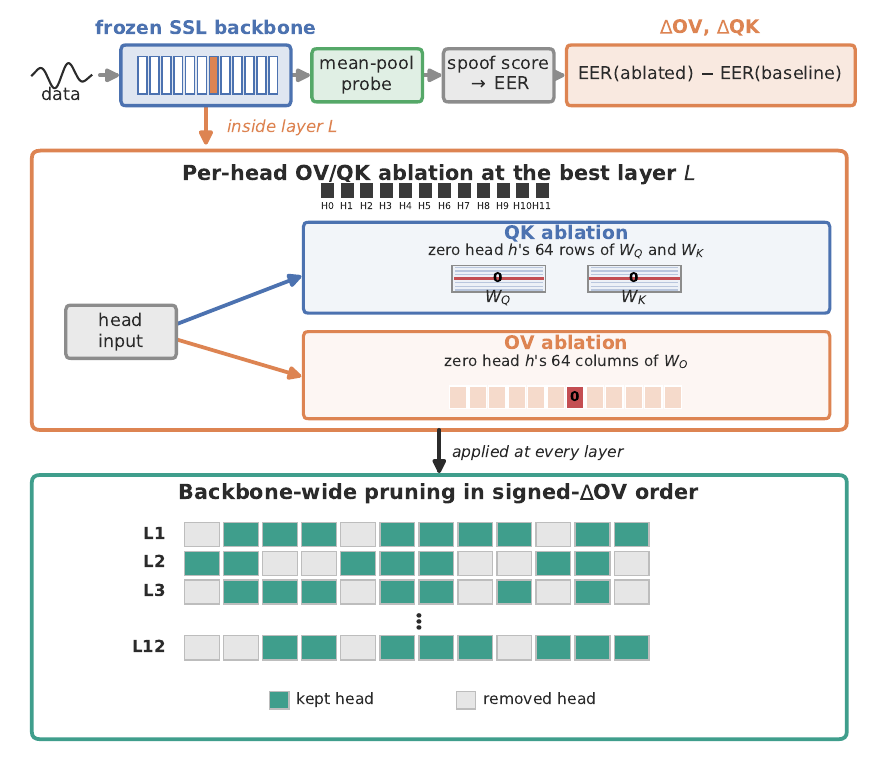}
  \caption{Method overview. \textbf{Top:} a frozen SSL backbone feeds a mean-pooling probe whose spoof-detection EER defines each head's causal effect (EER under ablation minus baseline). \textbf{Middle:} at the best probe layer $L$, each head splits into a QK path ($W_Q,W_K$, where it attends) and an OV path ($W_V,W_O$, what it writes); zeroing each path gives $\Delta\mathrm{QK}$ and $\Delta\mathrm{OV}$. \textbf{Bottom:} applying the signed-$\Delta\mathrm{OV}$ ordering across all twelve layers removes the heads it ranks unhelpful (grey) and keeps the rest (teal), with no retraining.}
  \label{fig:method}
\end{figure*}
\section{Related work}
\label{sec:relwork}
\vspace{-1mm}
\subsection{SSL backbones for spoof detection}

Self-supervised backbones for deepfake speech detection emerged with the introduction of Wav2Vec2-AASIST~\cite{tak2022sslantispoofing}, which fine-tunes a Wav2Vec2 frontend with an AASIST graph-attention back-end~\cite{jung2022aasist}, building on a line of end-to-end neural anti-spoofing systems~\cite{tak2021rawnet2}. For the ASVspoof~5 benchmark, the top systems combine frozen SSL backbones with attentive-pooling or multi-head pooling back-ends~\cite{rohdin2024but,chan2024fusion}. Layer-wise probing of these backbones has shown that intermediate transformer layers carry the most discriminative information for the task, both for WavLM~\cite{wang2024wavlm} and across SSL families~\cite{naacl2025layerwise}; these analyses treat each layer as an atomic unit.
\vspace{-1mm}
\subsection{Head-level analysis and mechanistic interpretability}
\vspace{-1mm}
Prior work on head-level analysis of speech SSL models has been driven by computational efficiency-related concerns. Structured pruning approaches~\cite{wang2023taskagnostic} learn binary head masks via $L_0$ regularization, producing compact backbones that maintain performance across SUPERB tasks~\cite{yang2021superb} but yielding no per-head functional interpretation. The mechanistic-interpretability literature, comprising single-head ablation~\cite{michel2019sixteenheads}, functional-role taxonomies~\cite{voita2019heads}, end-to-end circuit analyses~\cite{wang2022interpretability}, and the OV/QK circuit decomposition we adopt here~\cite{elhage2021framework}, has so far developed entirely for natural language processing (NLP) transformers. We bring this toolkit to a speech SSL backbone evaluated using a deepfake speech detection benchmark.

\section{Methodology}
\label{sec:method}

\subsection{Setup and notation}

 Figure~\ref{fig:method} gives an overview of the analysis. We keep the SSL backbone frozen and train one mean-pooling probe per transformer layer to discriminate bonafide from spoof utterances. The choice of probe is not essential to the results: the per-head causal roles we report are recovered almost unchanged under an attentive-pooling setup (rank-correlated at Spearman $+0.64$ on dev), so the analysis reflects the backbone. The backbones we analyse share a common architecture: 12 transformer layers, $H=12$ attention heads per layer, head dimension $d_h=64$, and hidden-state dimension $d=768$. Each attention head therefore operates on a 64-dimensional slice of the residual stream (the per-token hidden state each layer reads and writes).
Following the conceptual decomposition of \cite{elhage2021framework}, we treat each attention head as contributing through two distinct paths. The Output-Value (OV) path is the head's value and output projections ($W_V$ and $W_O$): it determines what content the head writes back into the residual stream. The Query-Key (QK) path is the head's query and key projections ($W_Q$ and $W_K$): it determines where the head attends. These two paths can be ablated independently.

\subsection{Per-head causal ablation}
\label{sec:method:ablation}

We probe each path causally by zeroing the relevant weight and measuring the resulting change in detection EER. We call these two changes $\Delta\mathrm{OV}$ and $\Delta\mathrm{QK}$. A positive value means removing the head hurt detection: the head was helping hence we refer to it as a \emph{detector}. A negative value means removing it helped: the head was working against detection, hence we refer to it as a \emph{suppressor}. Heads with near-zero effect are redundant.

\textbf{OV ablation -} For head $h$ at layer $L$, we zero the block of $d_h$ columns of the output projection $W_O$ that belongs to head $h$. This removes the head's contribution to the residual stream while leaving its attention pattern intact.

\textbf{QK ablation -} We zero out the corresponding rows of $W_Q$ and $W_K$. The head can then no longer determine to where it should attend: its attention falls back to the backbone's built-in positional bias, a fixed pattern independent of the content. The OV path is left intact. Because that positional bias remains, $\Delta\mathrm{QK}$ is a lower-bound estimate of how much a head's attention matters.
\vspace{-0.5mm}
\subsection{Cumulative ablation}
\label{sec:method:cumulative}

The single-head ablation above characterizes each head in isolation. To test whether the resulting roles are usable, we also ablate heads cumulatively. We rank the twelve heads of a layer by their signed, single-head $\Delta\mathrm{OV}$ and zero their OV paths one at a time in ascending order, so that the most suppressing heads are removed first.
EERs for development and evaluation sets are recorded after each step. Ordering by signed $\Delta\mathrm{OV}$ rather than by magnitude or at random is what makes the resulting curve interpretable: it groups the heads by function, so the curve traverses suppressors, near-redundant heads, and detectors in that order. If single-head roles stand and combine additively, this ordering predicts that EER should fall while the suppressor and redundant heads are removed and rise with the loss of detectors.

\subsection{Backbone-wide pruning}
\label{sec:method:cascade}

Cumulative ablations characterise a single layer. The same signed ordering also defines a pruning rule for the whole backbone. We sweep through layers in order and, for each one, rank the twelve heads by single-head signed $\Delta\mathrm{OV}$. Heads are ranked once per layer, using the state in which that layer is reached; scores are not recomputed after each removal within a layer. Layers are processed sequentially and the pruned state is carried forward, so each layer's ranking reflects all earlier removals.
  We then zero the output projections of those whose removal does not cause an increase in the development set EER, carrying the pruned state forward to the next layer. This pass is evaluated through a competitive multi-head factorised-attention (MHFA) detection back-end~\cite{rohdin2024but}, so the EER is that of a deployed system rather than a probe. No weights are retrained: pruning only removes heads whose removal does not degrade EER.

\subsection{Attention-only baseline}
\label{sec:method:n1}

To test whether attention-pattern inspection alone can identify the causally-important heads, we compute three attention-only statistics per head at the best probe layer for a fixed development sub-set: the L2 norm of the head attention output, the entropy of the head attention distribution averaged over tokens, and the mean per-token, maximum attention weight. We then compute the Spearman rank correlation between each statistic and the causal $|\Delta\mathrm{OV}|$.

\begin{figure*}[t]
  \centering
  \includegraphics[width=0.65\textwidth]{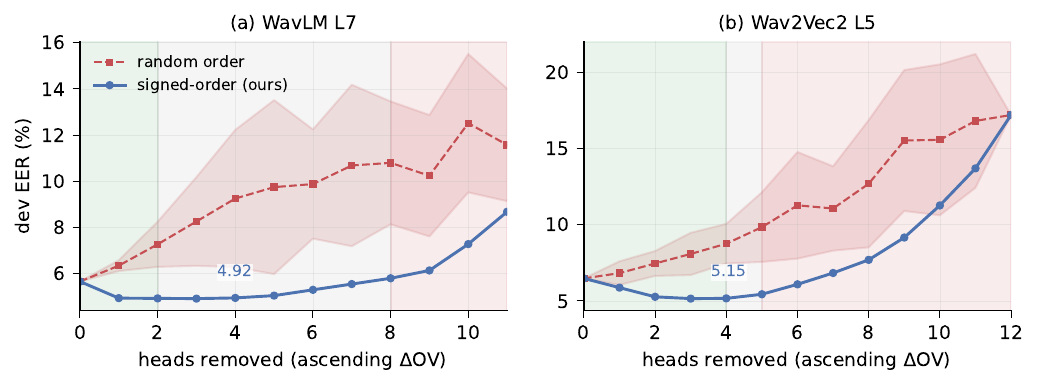}
  \caption{Cumulative OV ablation on ASVspoof~5 dev: heads are zeroed one at a time in ascending order of their single-head $\Delta\mathrm{OV}$, from the strongest suppressor to the strongest detector. Signed-order removal (blue) is compared against random-order removal (red; mean $\pm$ sd over six permutations).}
  \label{fig:cumulative}
\end{figure*}
\section{Experimental setup}
\label{sec:setup}

\textbf{Data -} We use ASVspoof~5~\cite{wang2024asvspoof5}. The train split contains attacks A01--A08, dev contains A09--A16 (unseen at training), and eval contains A17--A32, including seven adversarial post-processing attacks (A18, A20, A23, A27, A30--A32). All data are sampled at 16~kHz and are truncated or padded to 4 seconds duration.

\textbf{Backbones -} We analyse two frozen SSL backbones: WavLM-base~\cite{chen2022wavlm} and Wav2Vec2-base~\cite{baevski2020wav2vec2}. They share the common architecture described in Section~\ref{sec:method} (12 layers, 12 heads, $d=768$).  The OV/QK ablation procedure then transfers between them.

\textbf{Probes -} For each layer of each backbone we train a mean-pooling probe: a temporal average of the frame representations into a single 768-dimensional utterance representation, followed by a final linear layer to two logits, one for bonafide and one for spoof. Probes are trained with class-weighted, two-class cross-entropy using the full ASVspoof~5 train set (182{,}357 utterances), Adam optimiser~\cite{kingma2015adam}, a learning rate $10^{-3}$, and a batch size of 64. Identical training settings are used for both backbones.

\textbf{Best-layer selection -} For each backbone we select one transformer layer for in-depth head-level analysis, chosen by the layer-probing criterion of lowest full-dev EER: L7 for WavLM (5.39\%) and L5 for Wav2Vec2 (6.39\%). Several adjacent layers fall within $\pm 0.5$~pp of the minimum. To confirm that our central findings are not artefacts of this single-layer focus, we additionally run a cross-layer sweep of WavLM (Section~\ref{sec:results:taxonomy}).

\textbf{Detection back-end -} Mean-pooling probes isolate the per-head mechanism cleanly but EERs are above those of competitive systems. For the pruning evaluation (Section~\ref{sec:method:cascade}) we therefore additionally train, for each frozen backbone, a multi-head factorised-attention pooling back-end~\cite{rohdin2024but}, the standard high-performing readout for this task. The mechanistic analysis uses the mean-pooling probes; pruning results are reported using this back-end.

\textbf{Ablation evaluation -} Per-head ablations are evaluated using a sub-sample of development set (3000 bonafide utterances and 3000 utterances per dev attack) and using evaluation split (3000 bonafide and 3000 per eval attack). This attack-balanced sub-sample gives a baseline EER slightly different to that of the full-dev set used for layer selection: 5.66\% versus 5.39\% for WavLM, and 6.48\% versus 6.39\% for Wav2Vec2. To test whether the per-head phenomena are not confined to the best layer, we additionally run the same ablation at WavLM layers L4 through L11 on this sub-sample (Section~\ref{sec:results:taxonomy}).

\textbf{Cross-dataset evaluation -} To test whether the per-head structure depends on ASVspoof~5 specifically, we evaluate the same WavLM (L7) and Wav2Vec2 (L5) probes on three further corpora with no retraining: ASVspoof~2019 eval~\cite{wang2020asvspoof2019}, ASVspoof~2021 eval~\cite{liu2023asvspoof2021}, and the In-the-Wild corpus~\cite{muller2022inthewild}. ASVspoof~2019 is sub-sampled to 3000 bonafide and 3000 per attack; ASVspoof~2021 and In-the-Wild to 3000 bonafide and 9000 spoof. Per-attack balance is not needed here: these two corpora are used only for aggregate rank comparisons, not per-attack analysis. For each corpus we run the same single-head OV/QK ablation.

\vspace{-4mm}
\section{Results}
\label{sec:results}

\subsection{Functional structure at the best probe layer}
\label{sec:results:taxonomy}

\begin{figure}[!t]
  \centering
  \includegraphics[width=\columnwidth]{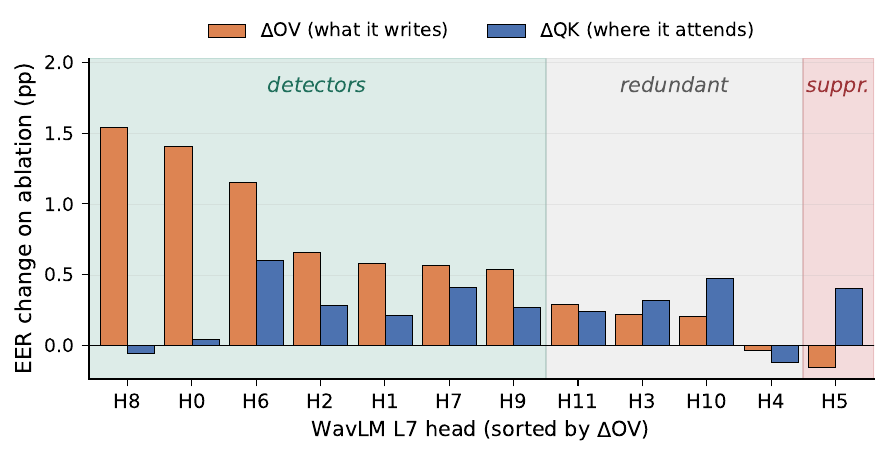}
  \caption{Per-head causal effect at WavLM~L7. Heads sorted by $\Delta$OV; shaded regions mark role by sign: detectors (positive, removal hurts), redundant (near zero), suppressors (negative, removal helps). Every detector is dominated by OV, not QK.}
  \label{fig:ovqk}
\end{figure}

Figure~\ref{fig:ovqk} shows $\Delta\mathrm{OV}$ and $\Delta\mathrm{QK}$ results for per-head ablation using WavLM Layer~7~(L7).  We focus first upon $\Delta\mathrm{OV}$ results.
Of the twelve heads, seven show clearly positive $\Delta\mathrm{OV}$ - H8, H0, H6, H2, H1, H7, H9. We designate this set as detectors. 
For H5, $\Delta\mathrm{OV}$ is negative, so its removal will lower the EER. We designate H5 as a suppressor. The remaining heads have small, still-positive $|\Delta\mathrm{OV}|$ ($\leq 0.3$\%).  These are redundant heads, contributing little to detection performance in isolation. Throughout, we label a head a detector when $\Delta\mathrm{OV} > +0.3$~pp, a suppressor when $\Delta\mathrm{OV} < -0.1$~pp, and redundant otherwise. All detector heads have larger $\Delta\mathrm{OV}$ than $\Delta\mathrm{QK}$ (Figure~\ref{fig:ovqk}): the content a head writes matters more than where it attends, under an ablation that retains positional bias (Section~\ref{sec:method:ablation}).

To test whether these assigned roles correlate in any way with detection performance, we ablate the heads cumulatively in ascending order of signed $\Delta\mathrm{OV}$ (Section~\ref{sec:method:cumulative}). 
Figure~\ref{fig:cumulative}a shows development set EERs as heads are removed one at a time.
Removal of the lowest $\Delta\mathrm{OV}$ heads first (blue, solid profile), namely the suppressors and redundant heads, results in the EER for the full-layer baseline of 5.66\% dropping to a minimum of 4.92\% once the three lowest-ranked heads (H5, H4, H10) are removed, a 13\% relative reduction with no retraining.
With removal of the remaining $\Delta\mathrm{OV}$ heads, the EER increases, with the steepest increases corresponding to the strongest detectors (H0, H8). 
The profile reflects the roles of each head illustrated in Fig.~\ref{fig:ovqk}: the heads whose removal degrades detection performance are exactly those designated as detectors. 
The red shaded area in Fig.~\ref{fig:cumulative} shows the range in EERs observed across six permutations of random head removal.  
The dashed red profile shows the average EER across the six permutations and never falls below that of the full-layer baseline.  
These results confirm the correlation between the functional roles derived from $\Delta\mathrm{OV}$ values and the detection EER.

Results for the same analysis applied to Wav2Vec2 L5 in Fig.~\ref{fig:cumulative}b show a similar trend.
Seven of the twelve heads are designated as detectors. 
Two are suppressors.
The removal of suppressor heads results in a drop in the EER from 6.48\% to 
5.15\%, a 20\% relative reduction, while removal of the detector heads results in substantially higher EERs.
Random-order removal again stays above the baseline.
We observed similar detector/redundant/suppressor splits at every WavLM layer: each mid layer (L4--L8) has four to nine heads with a strong causal effect (high $|\Delta\mathrm{OV}|$ values) and at least one suppressor, thinning to at most two for the weakly discriminative, deeper layers (L9--L11). We show later in Section~\ref{sec:results:pruning} how this per-layer structure can be exploited for backbone-wide pruning.

\subsection{Attention activity does not predict causal head importance}
\label{sec:results:n1}

\begin{figure}[t]
  \centering
  \includegraphics[width=0.75\columnwidth]{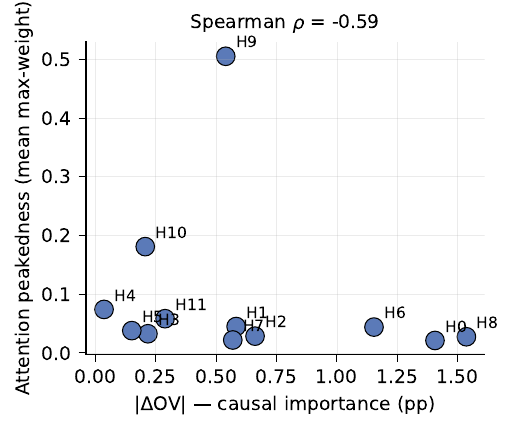}
  \caption{Attention (mean maximum attention weight per head) versus causal importance ($|\Delta\mathrm{OV}|$) at WavLM L7. The most peaked head (H9) is only a weak detector; the strongest detectors (H8, H0) have diffuse attention. Spearman $\rho = -0.59$.}
  \label{fig:n1}
\end{figure}

To test whether attention patterns can be used alone to identify causally-important heads, we measure the correlation to three attention-only statistics per head (Section~\ref{sec:method:n1}) with $|\Delta\mathrm{OV}|$ values.
Results are shown in Figure~\ref{fig:n1}. 
For WavLM the Spearman correlations are moderate but point the wrong way as evidence of a saliency heuristic: $-0.71$ for attention-output norm, $+0.55$ for entropy, and $-0.59$ for mean maximum attention weight. The head that attends most sharply and writes with the highest norm (H9) is only a weak detector, and the strongest detectors (H8, H0) have high-entropy attention and low output norm. In other words, choosing important heads by inspecting attention would result in selecting the worst-performing heads.

The same analysis applied to Wav2Vec2 L5 yields Spearman rank correlations of $+0.44$, $-0.74$, and $+0.69$ for the three attention-only statistics (comparable magnitude but opposite sign to results for WavLM). 
Results show that attention statistics do not reveal 
the heads that are most important to detection.
Attention is no substitute for causal ablation, echoing the wider debate on whether attention is explanation~\cite{jain2019attention,wiegreffe2019attention}.
The analyses that follow therefore rely on causal ablation throughout.

\subsection{Heads are attack specialists}
\label{sec:results:perattack}
\begin{figure*}[t]
  \centering
  \includegraphics[width=0.8\textwidth]{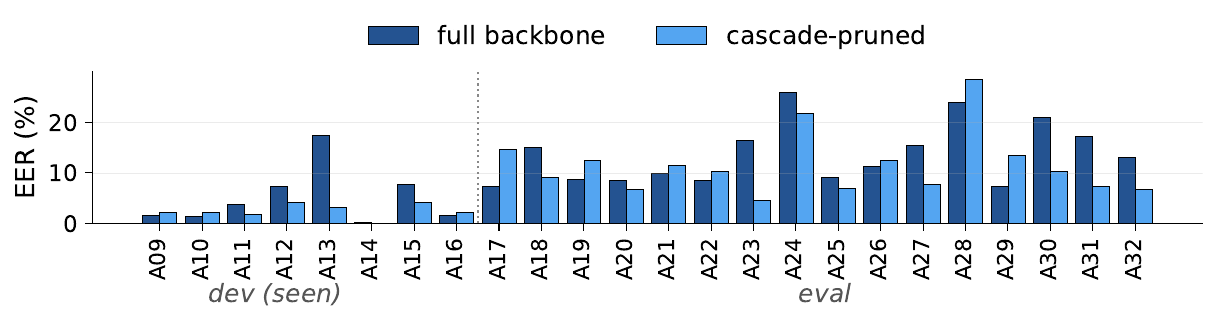}
  \caption{Per-attack EER on WavLM, full backbone versus signed-order cascade pruning, for the eight development attacks (used for pruning decisions) and the sixteen evaluation attacks.}
  \label{fig:perattack}
\end{figure*}

$\Delta\mathrm{OV}$ values shown in Fig.~\ref{fig:ovqk} are averages across the development set. 
Our analyses revealed that heads have attack-specific roles.\footnote{Per-attack, per-head results are too numerous to report individually. We hence report high-level, example findings only.}  
The clearest example was found to be H2, a medium-strength detector with a $\Delta\mathrm{OV}$ of $+0.66$\%. 
This, though, is due almost entirely to the detection of a single attack.
The removal of H2 increases the EER for attack A12 by 4.18~pp, more than four times the impact upon any other attack.
Its removal even decreases the EER for A13 by $1.13$~pp. 
H2 is an A12-specific detector. 
Similar analysis shows that H3 is an A13 detector
but an A12 suppressor.
Even the best detector on average, H8, exhibits substantial variation across attacks.
We observed similar trends for other heads and both backbones.

\subsection{Head roles shift with the attack set and corpus}
\label{sec:results:assignment}


Table~\ref{tab:wavlm_dev_vs_eval} lists all twelve L7 heads for the same ablation reported above, now also for the evaluation split (A17--A32).
For six heads, namely H8, H0, H6, H2, H1, H7, $\Delta\mathrm{OV}$ values are positive for both splits, with those for H0 and H8 increasing for evaluation data.  
These heads are consistent detectors.
$\Delta\mathrm{OV}$ values for H5 are negative for both splits; it is a consistent suppressor. H4 is negative on both splits too, but within the redundant range.
For H9 and H3, $\Delta\mathrm{OV}$ values switch sign. They are positive for the development split but negative for the evaluation split.
Their removal hurts for the development split but helps for the evaluation split.
This is not an example of heads acquiring a new function when tested using unseen data.
This reflects attack-specific effects, not new functions: development attacks are simply more \emph{similar} to the training attacks than evaluation attacks are.
Other heads are redundant. 
they have little impact on detection for either split.

\begin{table}[t]
\centering\small
\caption{WavLM L7 $\Delta\mathrm{OV}$ on dev versus eval, for all twelve heads.}
\label{tab:wavlm_dev_vs_eval}
\begin{tabular}{lrrl}
\toprule
Head & dev $\Delta\mathrm{OV}$ & eval $\Delta\mathrm{OV}$ & Category \\
\midrule
H8  & $+1.54$\% & $+2.27$\% & consistent detector \\
H0  & $+1.41$\% & $+2.52$\% & consistent detector \\
H6  & $+1.15$\% & $+1.08$\% & consistent detector \\
H2  & $+0.66$\% & $+0.68$\% & consistent detector \\
H1  & $+0.58$\% & $+0.75$\% & consistent detector \\
H7  & $+0.57$\% & $+0.84$\% & consistent detector \\
H9  & $+0.54$\% & $-0.62$\% & sign-switch \\
H11 & $+0.29$\% & $+0.74$\% & redundant \\
H3  & $+0.22$\% & $-0.12$\% & redundant \\
H10 & $+0.21$\% & $+0.02$\% & redundant \\
H4  & $-0.04$\% & $-0.19$\% & redundant \\
H5  & $-0.15$\% & $-0.35$\% & consistent suppressor \\
\bottomrule
\end{tabular}
\end{table}

We computed the same $\Delta\mathrm{OV}$ values for 
the ASVspoof~2019, ASVspoof~2021, and In-the-Wild corpora, for the same backbones and probes. 
For WavLM L7 we found that the per-head ordering for the ASVspoof~5 development split is only moderately correlated with that for the two most similar corpora (Spearman $+0.56$ for ASVspoof~2019, $+0.48$ for ASVspoof~2021) and much less correlated for the most dissimilar (Spearman $+0.09$ for In-the-Wild).
For Wav2Vec2 L5 the correlation is either low or negative ($+0.04$, $+0.30$, $-0.42$). 
Moreover, 
$\Delta\mathrm{OV}$ values also swap sign across corpora.
H6 is a detector for all ASVspoof datasets ($\Delta\mathrm{OV}$ values of up to $+1.15\%$) 
but is a suppressor for In-the-Wild ($-0.06\%$).
We observed the opposite trend for H5 which is a suppressor for ASVspoof corpora but a detector for In-the-Wild ($+1.25\%$).
The causal role of a given head is therefore not a fixed property of the backbone; it depends on the attack distribution and corpora and perhaps provides one explanation for why detection generalisation remains such a challenge. Still, as we show next, there is potential in our findings.

\subsection{The signed order is a usable pruning rule}
\label{sec:results:pruning}

$\Delta\mathrm{OV}$ orderings expose roles that can be used as a pruning criterion.
We extend the analysis from the single best layer to the whole backbone (Section~\ref{sec:method:cascade}), now evaluated on a complete detection system, namely the frozen backbone with the competitive MHFA back-end of Section~\ref{sec:setup}, rather than the diagnostic mean-pooling probe.
At the analysed layer, random-order removal never improves upon the full-layer baseline (Figure~\ref{fig:cumulative}) and attention-based selection fares no better (Section~\ref{sec:results:n1}); a matched baseline for the whole backbone remains to be done.
We prune every head whose removal does not degrade the EER for the development split, removing 64 of 144 WavLM heads and 56 of 144 Wav2Vec2 heads, and evaluate the pruned models in Table~\ref{tab:pruning}.
No weights are updated: the gains come purely from head ablation, so the recipe applies readily to similar systems.
For WavLM, EERs fall from 6.45\% to 2.73\% for the development split and from 14.45\% to 12.88\% for the evaluation split.
For Wav2Vec2, corresponding improvements are from 8.45\% to 2.94\% and from 21.97\% to 9.64\%. The gain is uneven across attacks (Fig.~\ref{fig:perattack}): pruning cuts EER sharply on some (A13, $17.5\%\rightarrow3.2\%$) and barely moves others.
For ASVspoof~2019, never used for head selection, EERs fall from 23.1\% to 12.8\% for WavLM and from 44.0\% to 11.8\% for Wav2Vec2, a substantial reduction.
The designation of heads as detectors or suppressors derived from one dataset hence transfers to better generalisation on another: a head without sufficient evidence of a positive contribution on development data risks degrading performance elsewhere, and should be removed.

The recipe also transfers to alternative detection systems.
Table~\ref{tab:external} shows results for two: the reimplementation of a strong WavLM+MHFA baseline~\cite{wang2024wavlm} trained using the ASVspoof~5 database and the XLSR+AASIST detector in~\cite{tak2022sslantispoofing} trained using the ASVspoof~2019~LA database.
For both, pruning decisions use the same signed-$\Delta\mathrm{OV}$ values derived for ASVspoof~5, again with no retraining, and each is evaluated using the benchmarks for which it was designed: ASVspoof~5 eval for the former (42 of 144 pruned heads) and ASVspoof~2019~LA, ASVspoof~2021~DF and In-the-Wild for the latter (32 of 384 pruned heads).
Pruning results in similar or better performance in all cases, with the most substantial gain for the ASVspoof~5 database and the particularly challenging ASVspoof~2021~DF database ($6.62\rightarrow4.40$).

\begin{table}[t]
\centering\footnotesize
\setlength{\tabcolsep}{3pt}
\caption{Backbone-wide signed-order head pruning of the frozen base backbones (no retraining), evaluated through the MHFA back-end. EER (\%), before $\rightarrow$ after pruning, on ASVspoof~5 dev and eval and out-of-domain on ASVspoof~2019.}
\label{tab:pruning}
\begin{tabular}{l c rrr}
\toprule
Backbone & Pruned & dev & eval & OOD'19 \\
\midrule
WavLM    & 64/144 & 6.45$\rightarrow$2.73 & 14.45$\rightarrow$12.88 & 23.1$\rightarrow$12.8 \\
Wav2Vec2 & 56/144 & 8.45$\rightarrow$2.94 & 21.97$\rightarrow$9.64  & 44.0$\rightarrow$11.8 \\
\bottomrule
\end{tabular}
\end{table}

\begin{table}[t]
\centering\small
\caption{The same signed-order pruning applied, with no retraining, to two further detection systems. EER (\%), before $\rightarrow$ after pruning.}
\label{tab:external}
\begin{tabular}{l l rr}
\toprule
System & Dataset & Base & Pruned \\
\midrule
WavLM\,+\,MHFA  & ASVspoof~5 eval & 3.41 & 1.91 \\
XLSR\,+\,AASIST & ASVspoof~2019 LA          & 0.23 & 0.22 \\
XLSR\,+\,AASIST & ASVspoof~2021 DF          & 6.62 & 4.40 \\
XLSR\,+\,AASIST & In-the-Wild               & 11.22 & 10.54 \\
\bottomrule
\end{tabular}

\end{table}

\section{Discussion and conclusions}
\label{sec:discussion}

We presented a methodology to assign one of three functional roles to the attention heads of a speech SSL backbone: detectors, suppressors, and redundant heads. We applied it to two base-sized backbones, WavLM and Wav2Vec2, and our findings are scoped to those systems and to the corpora evaluated here.
We find that heads act as specialised detectors, a functional structure that the detection probe surfaces rather than creates: it is recovered under a different pooling read-out, so it is a property of the backbone and not of the classifier.
We furthermore show that the pruning of suppressor heads improves detection on unseen attacks and, consistently, out of domain; the same recipe also improves other back-end classifiers across four corpora.

Three limitations remain: role labels are point estimates of $\Delta\mathrm{OV}$ without confidence intervals; head specialisation is shown by example rather than systematically; and single-head ablation is blind to interactions between heads.
The rule also relies on the development set being representative: a different selection corpus may select different heads, although the gains reported here transfer to corpora never used for selection.
Fine-tuning after pruning might improve results even further. This is the subject of our current work.
We are also studying how to combine pruning with other approaches to reduce computational cost.
Finally, since heads specialise to individual attacks, the vector of per-head causal effects forms an attack-specific signature that may support source tracing.

\vspace{-1mm}
\section{Acknowledgments}
This work was supported by the COMPROMIS project (ANR22-PECY-0011), funded by the French Agence Nationale de la Recherche under the France 2030 program.

\section{Generative AI Use Disclosure}
Generative AI tools were used to help with debugging implementation issues, and reasoning about computational resource management, and to help improve and condense the writing. All experimental design choices, data analysis and scientific claims are the authors' own.

\balance
\bibliographystyle{IEEEtran}
\bibliography{references}

\end{document}